\documentclass[
 reprint,
 amsmath,amssymb,
 aps,prb,
 superscriptaddress,
 longbibliography,
]{revtex4-2}

\usepackage{graphicx}
\usepackage{bm}
\usepackage[colorlinks=true,linkcolor=blue,citecolor=blue,urlcolor=blue]{hyperref}
\newcommand{\GL}{\Gamma_{\mathrm{L}}}
\newcommand{\GR}{\Gamma_{\mathrm{R}}}
\newcommand{\Vmod}{V_{\mathrm{cav}}}      % grille de modulation (figure)
\newcommand{\Vmirror}{V_{\mathrm{mirror}}} % grilles d'extremite de la cavite
\newcommand{\VDR}{V_{\mathrm{DR}}}
\newcommand{\VSD}{V_{\mathrm{SD}}}
\newcommand{\ed}{\epsilon_d}

\begin{document}

\title{Reflection phase of a Kondo quantum dot probed by
Fabry--P\'erot interferometry}

\author{D. Fossion}
\email{diego.fossion@uclouvain.be}
\affiliation{Univ. Grenoble Alpes, CNRS, Institut N\'eel, 25 avenue des Martyrs, 38000 Grenoble, France}
\affiliation{Univ. Grenoble Alpes, CEA, Grenoble INP, IRIG-Pheliqs, 38000 Grenoble, France}

\author{V. Champain}
\affiliation{Univ. Grenoble Alpes, CEA, Grenoble INP, IRIG-Pheliqs, 38000 Grenoble, France}

\author{S. Mohapatra}
\affiliation{Universit\'e Paris-Saclay, CNRS, Centre de Nanosciences et de Nanotechnologies (C2N), 10 Boulevard Thomas Gobert, 91120 Palaiseau, France}

\author{A. Cavanna}
\affiliation{Universit\'e Paris-Saclay, CNRS, Centre de Nanosciences et de Nanotechnologies (C2N), 10 Boulevard Thomas Gobert, 91120 Palaiseau, France}

\author{U. Gennser}
\affiliation{Universit\'e Paris-Saclay, CNRS, Centre de Nanosciences et de Nanotechnologies (C2N), 10 Boulevard Thomas Gobert, 91120 Palaiseau, France}

\author{D. Mailly}
\affiliation{Universit\'e Paris-Saclay, CNRS, Centre de Nanosciences et de Nanotechnologies (C2N), 10 Boulevard Thomas Gobert, 91120 Palaiseau, France}

\author{B. Hackens}
\affiliation{Institute of Condensed Matter and Nanoscience (IMCN), UCLouvain, B-1348 Louvain-la-Neuve, Belgium}

\author{L. Jansen}
\affiliation{Univ. Grenoble Alpes, CEA, Grenoble INP, IRIG-Pheliqs, 38000 Grenoble, France}

\author{X. Jehl}
\affiliation{Univ. Grenoble Alpes, CEA, Grenoble INP, IRIG-Pheliqs, 38000 Grenoble, France}

\author{S. De Franceschi}
\affiliation{Univ. Grenoble Alpes, CEA, Grenoble INP, IRIG-Pheliqs, 38000 Grenoble, France}

\author{B. Brun-Barri\`ere}
\affiliation{Univ. Grenoble Alpes, CEA, Grenoble INP, IRIG-Pheliqs, 38000 Grenoble, France}

\author{H. Sellier}
\email{hermann.sellier@neel.cnrs.fr}
\affiliation{Univ. Grenoble Alpes, CNRS, Institut N\'eel, 25 avenue des Martyrs, 38000 Grenoble, France}

\date{\today}

\begin{abstract}
The transmission phase of a Kondo-correlated quantum dot is universal: it locks
close to $\pi/2$ in the local-moment regime, as dictated by the Friedel sum
rule. Its reflection counterpart, which governs the behavior of a Kondo
impurity embedded in a larger coherent circuit, has remained essentially
unexplored. Here we probe the reflection phase of a GaAs/AlGaAs quantum dot in
the Kondo regime by coupling one of its reservoirs to an electronic
Fabry--P\'erot cavity. In contrast with the transmission phase, this
reflection phase is not universal: it acquires an additional contribution
controlled by the tunnel-barrier asymmetry, so that the phase accumulated
across the valley is predicted to be $0$ for
$\GR<\GL$ and $2\pi$ for $\GR>\GL$. Measurements performed for coupling ratios $\GR/\GL$ between
 0.2 and $3.5$ reproduce these two limiting values.
Between them, however, the accumulated phase evolves continuously over almost
a decade in barrier asymmetry, instead of jumping between the two extremal
values as the zero-temperature scattering description requires.
\end{abstract}

\maketitle

The Kondo effect is a paradigmatic many-body phenomenon in condensed-matter
physics~\cite{Kondo1964,Coleman2015}. Below the Kondo temperature $T_{\mathrm{K}}$,
conduction electrons progressively screen a localized magnetic moment, leading
to the formation of a correlated singlet ground
state~\cite{Nozieres1974,Wilson1975}. Owing to its universal scaling behavior,
governed by the single energy scale $T_{\mathrm{K}}$, the Kondo effect has become a
cornerstone of strongly correlated electron physics.

A similar Kondo screening mechanism occurs in semiconductor quantum dots (QDs)
containing an odd number of electrons, where the unpaired electron spin acts
analogously to a magnetic impurity~\cite{GoldhaberGordon1998,Cronenwett1998}.
When the tunnel barriers are sufficiently transparent, enhanced spin-flip
cotunneling processes between the dot and its metallic leads enable the
conduction electrons to collectively screen the localized spin, resulting in a
singlet ground state.

Quantum dots also give direct access to scattering properties through transport
interferometry. While the transmission amplitude is obtained from conductance
measurements, the transmission phase can be extracted in Aharonov--Bohm loop
geometries, where it exhibits a characteristic locking near $\pi/2$ at low
temperature in the Kondo regime, consistent with the Friedel sum
rule~\cite{Ji2000,Schuster1997,Takada2014}.

By contrast, the reflection phase of a Kondo impurity remains largely unexplored \cite{Brun2016}, despite its importance for coherent hybrid nanostructures such as dot-cavity devices \cite{Roosler2015, Simon2006, Silva2017} and coupled-impurity architectures \cite{Nicoli2018}. Reflection processes become particularly relevant whenever a quantum dot is embedded in a larger interferometric environment.

In this work, we experimentally probe the reflection phase of a Kondo quantum
dot by coupling one of its reservoirs to a Fabry--P\'erot (FP) interferometer.
From the interference pattern, we extract the reflection phase and show that,
unlike the transmission phase, it depends strongly on the asymmetry of the
tunnel barriers, ranging from 0 to $\pi$ in the Kondo regime. Our results thus reveal a nonuniversal aspect of
phase-coherent Kondo transport.

\begin{figure*}[t]
\includegraphics[width=\textwidth]{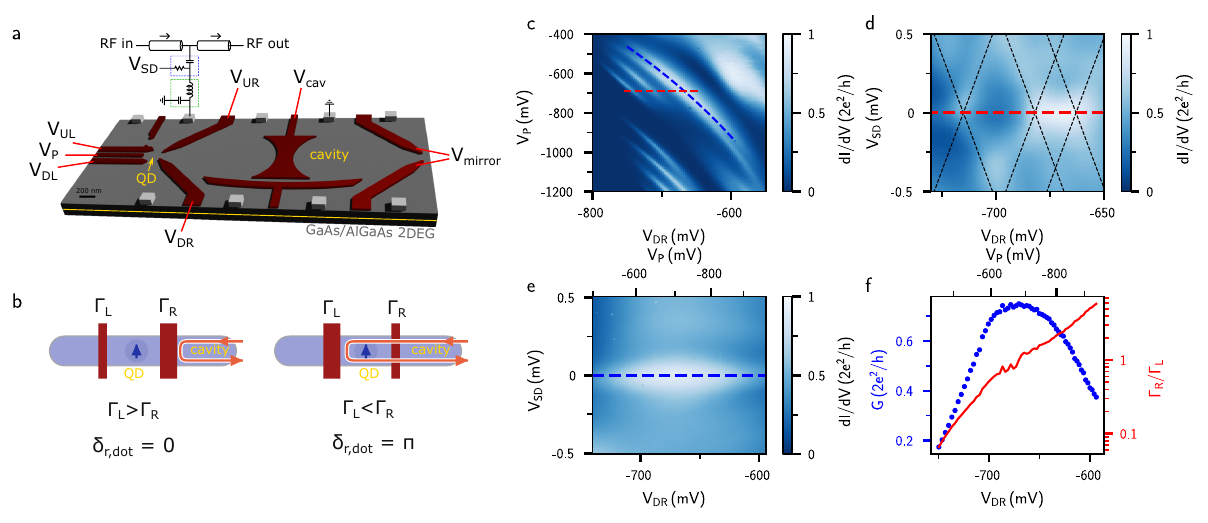}
\caption{\label{fig1}%
Device and characterization of the Kondo regime.
(a) Gate layout on the GaAs/AlGaAs heterostructure and radio-frequency
reflectometry circuit. The quantum dot (QD) is defined by $V_{\rm UL}$, $V_{\rm P}$,
$V_{\rm UR}$ and $\VDR$, the lower contact being pinched off by $V_{\rm DL}$;
the Fabry--P\'erot cavity is closed by the mirror gates $\Vmirror$, and
$\Vmod$ tunes the electronic wavelength inside it.
(b) Reflection phase of the dot, set by the barrier asymmetry. For
$\GR < \GL$ electrons incident from the cavity barely penetrate the dot and
acquire no Kondo phase shift ($\delta_{\rm r,dot} = 0$); for $\GR > \GL$ they enter the
dot, are reflected by the left barrier, and thus acquire twice the scattering
phase $\delta = \pi/2$ ($\delta_{\rm r,dot} = \pi$). 
(c) Zero-bias stability diagram $dI/dV(\VDR,V_{\rm P})$. Blue dashed line: center of the
Kondo valley studied here, along which the six configurations of
Fig.~\ref{fig3} are taken. Red dashed line: position of the line profile represented in d.
(d) Coulomb diamonds along red dashed line in c, at $V_\mathrm{P} = -691$~mV. The edges (black)
give $U = 350\ \mu$eV and $\alpha_{\rm DR} = 0.0185$; the zero-bias ridge in
the central odd-occupancy valley is the Kondo resonance.
(e) Bias spectroscopy along the center of the valley following the blue dashed line of (c) and varying $V_{\rm SD}$.  
(f)  Extraction of the barrier asymmetry. Blue: zero-bias conductance $dI/dV$ at
the center of the Kondo valley, taken along the blue dashed line of (c), as a
function of $\VDR$ and $V_\mathrm{P}$ . Red: corresponding ratio $\GR/\GL$ obtained by inverting
$G = (2e^2/h)\,4\GL\GR/(\GL+\GR)^2$ normalized to its maximum; since this expression is invariant under $\GR/\GL \to \GL/\GR$, the branch is fixed by
$\VDR$ acting on the right barrier.
Panel (a) is adapted from Ref.~\cite{Fossion2025}.}
\end{figure*}

\textit{Experimental setup}  --- The device is defined by metallic gates deposited on the surface of a
GaAs/AlGaAs heterostructure hosting a two-dimensional electron gas (2DEG)
located $100$~nm below the surface. The low temperature electron density and mobility are
$2.5\times 10^{11}$~cm$^{-2}$ and $2.5\times 10^{6}$~cm$^{2}$V$^{-1}$s$^{-1}$,
respectively. The sample is identical to that used in
Ref.~\cite{Fossion2025}, where the Kondo screening cloud was studied in the
same geometry. The quantum dot is tunnel coupled to three electronic reservoirs through
quantum point contacts. In the present work the lower contact is fully pinched
off, resulting in an effective two-terminal configuration
[Fig.~\ref{fig1}(a)]. The remaining gates control the dot
occupancy and the tunnel rates $\GL$ and $\GR$ to the left and right
reservoirs.

On the right side, a Fabry--P\'erot cavity is created by depleting the 2DEG
under the mirror gates held at $\Vmirror = -800$~mV, defining a structure
approximately $3.2\ \mu$m long [Fig.~\ref{fig1}(a)]. Rather than changing
the cavity length, the interference pattern is tuned by the gate $\Vmod$,
which locally modifies the electronic wavelength over a short segment of the
cavity. This changes the local density of states in the right reservoir next to the dot and thereby modulates the effective coupling $\GR$ between the dot and the right reservoir
[Fig.~\ref{fig1}(b)]. The measured level spacing $\Delta \sim 150~\mu$eV (see SM section 1B) is consistent with the relation $\Delta=hv_{\rm F}/2L=140~\mu$eV for a cavity length $L=3.2~\mu$m and a Fermi velocity $v_{\rm F}=2.2\times10^5$~m/s. 

Transport is measured using radio-frequency
reflectometry~\cite{Vigneau2023}. A $372.7$~MHz excitation signal is applied to
a resonant circuit connected to the left reservoir. The amplitude and phase of
the transmitted signal yield the device admittance, which is converted into the
differential conductance $dI/dV$ (SM section 1A). A dc source-drain bias $\VSD$ is simultaneously
applied through a bias tee. All measurements are performed in a dilution
refrigerator with a base temperature of 50~mK.

The zero-bias charge stability diagram of Fig.~\ref{fig1}(c) shows the Kondo valley
studied in this work, which is located between two lines of Coulomb blockade resonances. To assess the Kondo origin of this feature, we first tune the dot occupancy using $V_\mathrm{DR}$ (along red dashed line Fig. \ref{fig1}(c)) and vary the source-drain bias voltage. The resulting Coulomb diamonds are shown in Fig. \ref{fig1}(d). The diamond centered around $\VDR = -670$ mV reveals a Kondo valley by the presence of a horizontal ridge of enhanced conductance. Consequently, following the blue dashed line in Fig.~\ref{fig1}(c) allows us to keep the dot occupancy at the same odd value (i.e., keep the dot in the Kondo valley), while $\VDR$ and $V_{\mathrm{P}}$ are varied jointly to tune the asymmetry between the left and right barriers.

Fig.~\ref{fig1}(e) highlights the Kondo peak when varying the bias voltage along the blue dotted line of Fig.~\ref{fig1}(c). From the width of the peaks, we can extract the Kondo temperature \cite{GoldhaberGordon1998,Cronenwett1998,vandewiel_unitary_2000,sasaki_integer_2000,jespersen_kondo_2006,kretinin_universal_2012} that varies from  850 to 1000 mK in the middle of the line (SM section 1C).

\begin{figure}[h]
\includegraphics[scale=1]{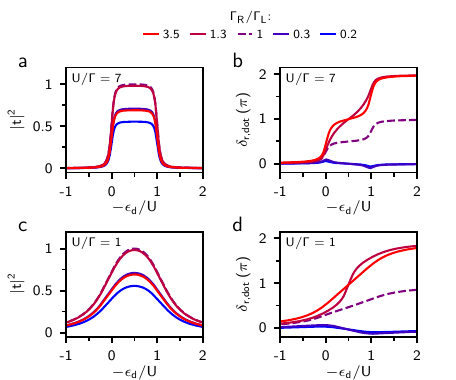}
\caption{\label{fig2}%
Single-level model of the quantum dot.
(a) Transmission probability $|t|^2$ as a function of $-\ed/U$ for
$\GR/\GL = 0.2$, $0.3$, $1$, $1.3$ and $3.5$, in the Kondo regime $U/\Gamma = 7$;
it is independent of the barrier asymmetry up to an overall prefactor.
(b) Corresponding reflection phase $\delta_{\rm r,dot}$, computed from Eq.~(\ref{eq:deltar2}).
The total phase shift across the Kondo valley evolves from $0$ for $\GR<\GL$ to $2\pi$ for
$\GR>\GL$, with $\delta_{\rm r,dot} = 0$ or $\pi$ in the middle of the valley.
(c),(d) Same as (a),(b) for $U/\Gamma = 1$, the regime of our sample
($U \approx 350~\mu$eV, $\Gamma \approx 320$--$380~\mu$eV). The plateaus are washed out and
$\delta_{\rm r,dot}$ varies smoothly across the valley, but the total phase shift is still
$0$ for $\GR<\GL$ and $2\pi$ for $\GR>\GL$. The corresponding simulated Fabry--P\'erot
interferograms are shown in SM section~S3~\cite{SM}.}
\end{figure}

\textit{Minimal model}  --- 
Before analyzing the interferometric measurements of the reflection phase, we present a theoretical prediction based on the Anderson model of a QD in the Kondo regime (see details in SM section S2). 
We consider a single level in the QD, with $\epsilon_{\mathrm{d}}$ its energy relative to the Fermi level and $U$ the Coulomb energy for two electrons in the dot. The dot is coupled to two one-dimensional leads with tunnel rates $\GL$ and $\GR$. All scattering properties of the dot are expressed through a scattering phase shift $\delta$, which is tied to the dot occupancy by the Friedel sum rule $\delta_{\rm \sigma} = \pi \langle n_d\rangle_{\rm \sigma} $ \cite{Friedel_1958}, with $\langle n_d\rangle_{\sigma}$ the average number of electrons with spin $\sigma$ on the dot level. It therefore displays a plateau at $\pi/2$ in the Kondo valley, where the dot hosts a local moment with spin fluctuations implying $\langle n_d\rangle_{\uparrow} = \langle n_d\rangle_{\downarrow}=1/2$ ~\cite{Gerland2000}. The transmission phase is the quantity $\delta$ itself, and the conductance depends on the
barrier asymmetry only through the prefactor $4\GL\GR/(\GL+\GR)^2$, highlighting a transmission of 1 when $\GR=\GL$. The phase of the reflection amplitude on the right side, $r_\mathrm{dot}$, is instead \cite{Pustilnik,Silverstrov_2000}
\begin{equation}
\delta_{\mathrm{r,dot}} = \delta + \tan^{-1}\!\left[\frac{\GR-\GL}{\GR+\GL}\,\tan\delta\right].
\label{eq:deltar2}
\end{equation}

Equation~(\ref{eq:deltar2}) is the central relation of this work. The reflection phase consists of the transmission phase $\delta$ \emph{plus} an additional term controlled by the barrier asymmetry. Unlike the universal transmission phase, this correction depends explicitly on $\GR/\GL$. In the Kondo valley, the reflection-phase plateau is at $0$, $\pi/2$ and $\pi$ for $\GR<\GL$, $\GR=\GL$ and $\GR>\GL$, respectively [Fig.~\ref{fig2}(b)].

The case $\GR<\GL$ is relatively intuitive since electrons from the right reservoir barely penetrate the quantum dot and therefore do not experience the Kondo phase shift. On the other hand, the case $\GR>\GL$ is more interesting and can be understood as electrons from the right reservoir entering the quantum dot and being reflected by the left barrier, therefore experiencing twice the transmission phase before returning to the right reservoir. Finally, the case $\GR=\GL$ is somewhat pathological since the transmission is unity and the reflection amplitude drops to zero, making the reflection phase irrelevant.

\begin{figure*}[t]
\includegraphics[scale=1]{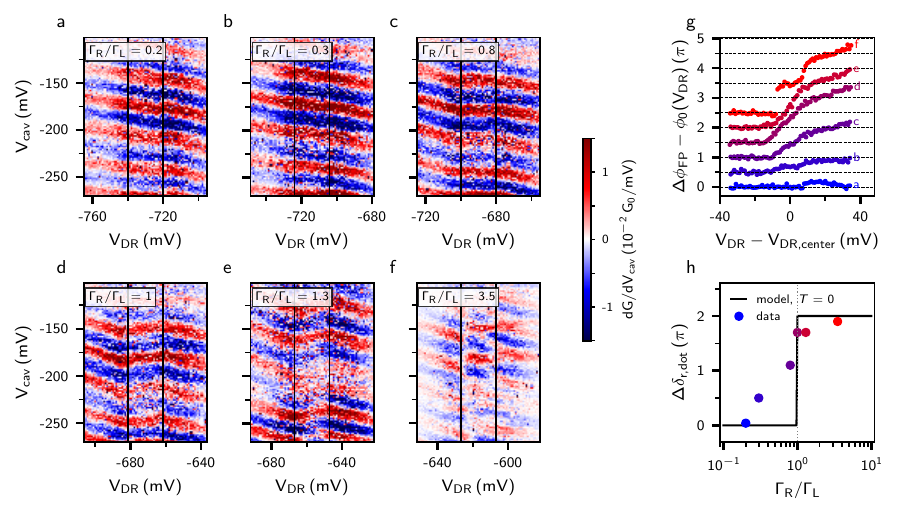}
\caption{\label{fig3}%
Measurement of the Kondo reflection phase for six tunnel-barrier asymmetries.
(a)--(f) Derivative $dG/d\Vmod$ of the conductance with respect to the
cavity gate, as a function of $\Vmod$ and $\VDR$, for
$\GR/\GL = 0.2$, 0.3, 0.8,  1, 1.3 and 3.5
(see text for the calibration). Each map is measured across the Kondo valley of Fig.~\ref{fig1}(c) at fixed $V_\mathrm{P} = -520$, $-560$, $-630$,
$-680$, $-700$ and $-870$~mV respectively. The vertical black lines mark the
Kondo valley, $\VDR^{\rm center} \pm 10$~mV. The Fabry--P\'erot fringes drift
linearly with $\VDR$ through the capacitive action of this gate on the cavity,
and undergo an additional shift across the valley.
(g) Fringe phase $\Delta\phi_{\rm FP}$ versus
$V_{\rm DR}-V_{\rm DR}^{\rm center}$, obtained from the argument of the complex Fourier
component at the dominant Fabry--P\'erot frequency, after subtraction of a linear drift
$\phi_0(V_{\rm DR})$ fitted on the low-$V_{\rm DR}$ side of each valley (raw phase and drift
in the Supplemental Material~\cite{SM}). Curves are offset vertically by $0.5\pi$ for clarity,
and the color encodes the asymmetry ratio, from $\GR/\GL = 0.2$ (blue) to $3.5$ (red).
Dashed horizontal lines mark multiples of $\pi/2$.
(h) Total phase shift $\Delta\delta_{\rm r,dot}$ accumulated across the Kondo valley, extracted
from (g), versus $\GR/\GL$ (same colors), compared with the model at $T=0$
(black line), which predicts a step from $0$ for $\GR<\GL$ to $2\pi$ for $\GR>\GL$.
The measured phase shift increases from $\simeq 0$ to $\simeq 2\pi$ over a broad range
of asymmetries around $\GR/\GL = 1$.}
\end{figure*}
The total reflection phase accumulated across the Kondo valley (after adding two electrons in the dot) has only two possible values in this model, 0 or $2\pi$. The exact shape of the phase evolution depends however strongly on the ratio $\Gamma_{\rm R}/\Gamma_{\rm L}$ (increasing either smoothly or step-like) and on the ratio $U/\Gamma$ with $\Gamma=\Gamma_{\rm R}+\Gamma_{\rm L}$. This is shown in Fig. \ref{fig2} (b) and (d) with $U/\Gamma = 7$ and $U/\Gamma=1$ respectively.
The plateau of $\delta_{\rm r,dot}$ at $\pi$ (for $\GR > \GL$) is fully developed only if
the dot remains in the Kondo regime over most of the valley, i.e. for $U \gg \Gamma$
[Fig.~\ref{fig2}(b)]. For larger couplings, the dot is in the mixed-valence regime
except in a narrow region around the middle of the valley, and the plateau is washed out
[Fig.~\ref{fig2}(d)]. The Kondo regime is indeed restricted to
$-U + \Gamma/2 < \ed < -\Gamma/2$~\cite{Gerland2000}. Close to the regime  $U/\Gamma=1$, as in our sample, this window shrinks to the middle of the valley.

\textit{Interferometric sensing} --- The reflection phase is not accessible by transport measurement in a system composed solely of a quantum dot as it only gives access to the absolute value of the transmission coefficient. Previous experiments measured the transmission phase by embedding a QD in one arm of an Aharonov--Bohm ring \cite{Ji2000,Schuster1997,Takada2014}. Conversely, we use here the quantum dot as one mirror of a Fabry--Pérot interferometer and probe the reflection phase of the quantum dot.  A Fabry--Pérot interferometer consists of two partially transmitting mirrors separated by a distance $L$.  In our setup the left mirror is defined by the quantum dot, whose scattering amplitudes $t_\mathrm{dot}$ and $r_\mathrm{dot}$ (on the cavity side) are given in SM section 2; the second mirror is
the cavity end delimited by the depleted region under the gates labeled $V_{\rm mirror}$ in Fig.~\ref{fig1}(a).

The total transmission amplitude through the dot–cavity system, from the source on the left to the grounded drain on the right, reads  
\begin{equation}
t_{\rm total} = \frac{t_{\mathrm{mirror}} t_{\mathrm{dot}} e^{i\phi}}{1-r_{\mathrm{mirror}}r_{\mathrm{dot}}e^{2i\phi}},
\label{eq:FP}
\end{equation}
where $t_{\rm mirror(dot)}$ and $r_{\rm mirror(dot)}$ denote the transmission and reflection
amplitudes of the mirror gate and of the dot, and $\phi = kL+\delta\phi(V_{\mathrm{cav}})$ is the dynamical phase accumulated between the two
mirrors taking into account the influence of the gate voltage $V_{\mathrm{cav}}$. Because Eq.~(\ref{eq:FP}) involves the product $r_{\mathrm{mirror}}r_{\mathrm{dot}}$, the resonance condition is determined by $ \phi_\mathrm{FP}= 2 \phi+\delta_{\mathrm{r,dot}}(\VDR)+\delta_{\mathrm{r,mirror}} =n \times 2\pi$. 
Consequently, any variation of the reflection phase of the dot $\delta_{\mathrm{r,dot}}$ as a function of the QD gate voltage $V_{\rm DR}$ translates into a
rigid displacement of the interference fringes recorded as a function of $V_{\rm cav}$. Examples of simulated interferograms are shown in SM section~S3 for $\GR/\GL = 0.2$ and $3.5$.

\textit{Measurement of the reflection phase} --- The Kondo reflection phase is measured by sweeping the cavity gate voltage $V_{\rm cav}$ to record the interference fringes, and also scanning the QD gate voltage $V_{\rm DR}$ to explore the evolution of the reflection phase across the Kondo valley at fixed $V_{\rm P}$ [scan parallel to the red line in Fig.~\ref{fig1}(c)]. Different values of $V_{\rm P}$ are studied, each one corresponding to a different asymmetry ratio $\Gamma_{\rm R}/\Gamma_{\rm L}$ along the blue line in Fig.~\ref{fig1}(c). Note that $\VDR$ tunes both the dot level and the right tunnel barrier, so that $\GR$ varies across each map; the Kondo valley is consequently not symmetric about its center, and the ratio quoted for each configuration is the value at its center. The asymmetry ratio $\GR/\GL$ of each configuration is obtained from the zero-bias conductance at the center of the Kondo valley, $G = (2e^2/h)\,4\GL\GR/(\GL+\GR)^2$, normalized to its maximum (see Fig. \ref{fig1}(f)). Since this expression is invariant under $\GR/\GL \to \GL/\GR$, the branch is fixed by the gate that is varied, $\VDR$ acting on the right barrier. 

The resulting data are shown in Fig.~\ref{fig3}(a)--(f), which display the derivative
$dG/dV_{\mathrm{cav}}$ (raw data are provided in SM S4) as a function of $V_{\mathrm{cav}}$ and $\VDR$.
The Fabry--P\'erot oscillations exhibit an overall linear drift with $\VDR$:
changing this gate voltage slightly modifies the electrostatic potential in the cavity and
therefore the effective cavity length. In addition to this background drift,
an extra phase shift develops across the Kondo valley, delimited by the
vertical black lines.

To extract the phase of the oscillations, we Fourier transform the conductance with
respect to $\Vmod$ at each value of $\VDR$ (see SM section S4). The phase
$\Delta\phi_{\rm FP}$ is the argument of the complex Fourier component at the dominant
Fabry--P\'erot frequency. A linear background drift $\phi_0(\VDR)$, fitted on the
low-$\VDR$ side of the valley, is then subtracted, and the resulting phase is shown in
Fig.~\ref{fig3}(g) for all barrier asymmetries. This correction is performed
independently for each configuration, since the capacitive coupling between $\VDR$ and
the cavity changes from one configuration to another (see SM section S4).  

For the smallest asymmetry ratio (curve a), no phase shift is observed, as predicted by
the model. For intermediate ratios (curves b--e), the phase increases approximately
linearly across the Kondo valley, and the overall change grows progressively from $0$
to $2\pi$ as $\GR/\GL$ increases. This contrasts with the model, which predicts an
overall change of either $0$ or $2\pi$. Finally, for the largest ratio,
$\GR/\GL \approx 3.5$ (curve f), the phase no longer increases linearly but in two steps
of about $\pi$.

Figure~\ref{fig3}(h) shows the total phase accumulated across the Kondo valley,
$\Delta\delta_{\rm r,dot}$, as a function of $\GR/\GL$. The two extreme configurations
agree with the predicted values: $\Delta\delta_{\rm r,dot} \simeq 0$ for
$\GR/\GL = 0.2$ and $\Delta\delta_{\rm r,dot} \simeq 2\pi$ for $\GR/\GL = 3.5$.

\begin{figure}[t]
\includegraphics[scale=1]{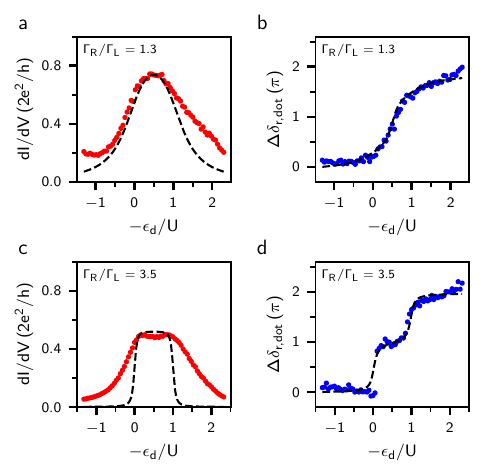}
\caption{\label{fig4}%
Conductance and reflection phase across the Kondo valley, compared with the model with the experimentally measured charging energy $U = 350~\mu$eV.
(a),(b) $\GR/\GL \approx 1.3$: conductance (a) and reflection phase (b) versus $-\ed/U$.
Black lines: model plotted with a single coupling
$\Gamma \simeq 380~\mu$eV ($U/\Gamma \approx 1$), the value deduced from
$T_{\rm K}$.
(c),(d) Same for $\GR/\GL \approx 3.5$. Black lines: model with $\Gamma \approx 50~\mu$eV
($U/\Gamma \approx 7$), which reproduces the two-step shape of the phase (d) but not
the width of the conductance peak (c), nor the coupling deduced from $T_{\rm K}$  (see SM section S1C \cite{SM}).}
\end{figure}

The transition between the two limits, however, is not the abrupt step
predicted by the model. The measured phase shift grows continuously with
$\GR/\GL$, i.e. it spreads over almost a decade in barrier asymmetry.
The origin of the crossover remains an open question.

Beyond the accumulated phase, the shape of the phase evolution across the
valley carries information on the energy scales of the dot, mainly $U$ and $\Gamma$.

For the case $\GR/\GL = 1.3$ shown in Fig.~\ref{fig4} (a-b), the evolution of the phase and the conductance are well captured by the theoretical model when fixing $U = 350~\mu$eV obtained from the Coulomb diamonds and $\Gamma\approx 380  \mu$eV, deduced from $T_\mathrm{K}$ (see SM section S1C). For the most asymmetric configuration on the $\GR > \GL$ side,
$\GR/\GL = 3.5$, shown in Fig.~\ref{fig4} (c-d), the phase and the conductance cannot be described consistently: the phase varies across the edges of the Kondo valley on an
energy scale of about $50\ \mu$eV, while the conductance varies on the much
larger scale $\Gamma \simeq 320\ \mu$eV inferred from $T_{\rm K}$ (see SM section S1C). A separation between the scale governing the reflection phase and the one
governing the conductance is not contained in the single-level description
either, and could possibly share its origin with the crossover of
Fig.~\ref{fig3}(h).

\textit{Conclusion} --- We have measured the reflection phase of a quantum dot in the Kondo regime by
coupling one of its reservoirs to an electronic Fabry--P\'erot cavity and by
Fourier-analyzing the resulting interference fringes. In contrast with the
transmission phase, which is universal and locks near $\pi/2$ in the
local-moment regime, the reflection phase is governed by
the tunnel-barrier asymmetry. The phase accumulated across the
Kondo valley is equal to
$0$ for $\GR\ll\GL$ and $2\pi$ for $\GR\gg\GL$.

The transition between these two limits is a continuous crossover spanning almost a decade in $\GR/\GL$,
where the model allows only a step. The model also fails in explaining the distinct energy scales observed for the conductance and the phase at
$\GR/\GL = 3.5$. These discrepancies indicate that a zero-temperature, single-level
description of the reflection amplitude is incomplete and call for
finite-temperature numerical renormalization group calculations. More broadly,
our results show that phase-coherent Kondo transport is non-universal in the
reflection channel, a feature that must be taken into account whenever a Kondo
impurity is embedded in a larger coherent circuit.

% ======================================================================
\begin{acknowledgments}
We thank C. B\"auerle and S. Florens for illuminating discussions, and F. Gay and the LATEQS technical staff for their assistance during the measurements. This work received financial support from the Agence Nationale de la Recherche under contract ANR-18-CE30-0027 ``KONEX''.
\end{acknowledgments}

\section*{Data availability}
The data that support the findings of this article are openly available at
\url{https://doi.org/10.5281/zenodo.25656974} 

% ======================================================================

\end{document}

\title{Supplemental Material for\\
``Reflection phase of a Kondo quantum dot probed by
Fabry--P\'erot interferometry''}

\author{D. Fossion}
\affiliation{Univ. Grenoble Alpes, CNRS, Institut N\'eel, 38000 Grenoble, France}
\affiliation{Univ. Grenoble Alpes, CEA, Grenoble INP, IRIG-Pheliqs, 38000 Grenoble, France}

\author{V. Champain}
\affiliation{Univ. Grenoble Alpes, CEA, Grenoble INP, IRIG-Pheliqs, 38000 Grenoble, France}
\author{S. Mohapatra}
\author{A. Cavanna}
\author{U. Gennser}
\author{D. Mailly}
\affiliation{Universit\'e Paris-Saclay, CNRS, C2N, 91120 Palaiseau, France}
\author{B. Hackens}
\affiliation{IMCN, UCLouvain, B-1348 Louvain-la-Neuve, Belgium}
\author{L. Jansen}
\author{X. Jehl}
\author{S. De Franceschi}
\author{B. Brun-Barri\`ere}
\affiliation{Univ. Grenoble Alpes, CEA, Grenoble INP, IRIG-Pheliqs, 38000 Grenoble, France}

\author{H. Sellier}
\affiliation{Univ. Grenoble Alpes, CNRS, Institut N\'eel, 38000 Grenoble, France}

\date{\today}

\maketitle

\tableofcontents
\bigskip
\newpage

% ======================================================================
\section{Device, gate configuration and measurement setup}
% ======================================================================

\subsection{Radio-frequency measurement}

\begin{figure}[!h]
    \centering
    \includegraphics[width=12cm]{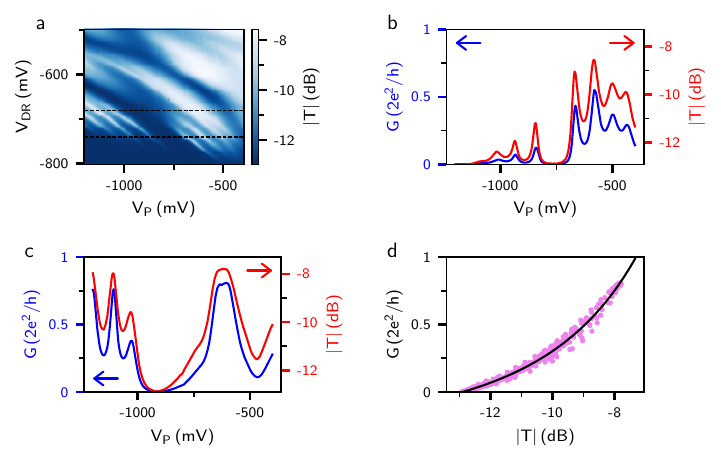}
    \caption{
    Conversion from RF signal to differential conductance.
    (a) Transmission coefficient $|T|$ as a function of $V_{\rm DR}$ and $V_{\rm P}$ at a frequency of $372.7$~MHz, highlighting Coulomb peaks. 
    (b,c) Cuts of the transmission map (red curves) along the dashed lines in (a) at $V_{\rm DR}=-740$~mV and $-680$~mV, respectively. In addition, the differential conductance is measured with $V_{\rm AC}=10~\mu$V at 77~Hz. A resistance of 20~k$\Omega$ is removed to take into account the ohmic contacts and the fridge line resistances. 
    (d) Differential conductance as a function of $|T|$. The pink dots are the data from both (b) and (c), and the black line is the extracted conversion curve.
    }
    \label{Device2_Reflecto}
\end{figure}

Transport is measured by radio-frequency reflectometry at $372.7$~MHz on a
resonant tank circuit connected to the left ohmic contact while the opposite contact on the cavity side is grounded. The demodulated
amplitude of the transmitted signal is converted into the differential conductance $dI/dV$ using a calibration performed on the Coulomb peaks as shown in Figure \ref{Device2_Reflecto}. 

\subsection{Fabry-Pérot cavity}
\begin{figure}[h]
\includegraphics[scale=1]{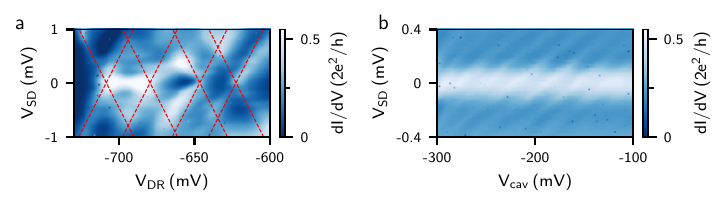}
\caption{Dot--cavity system. (a) Conductance measured as a function of $\VDR$, which tunes the dot occupancy, and of the DC source-drain voltage $V_{\rm SD}$ applied on the left ohmic contact using a bias tee. The Coulomb blockade diamond centered around $\VDR = -680$~mV displays a zero-bias Kondo ridge. Here the mirror gates are set to $\Vmirror = -800$~mV, forming the FP cavity and giving rise to the additional horizontal lines of increased conductance. (b) Conductance as a function of $V_{\rm cav}$, the gate used to tune the Fabry--Pérot interference, measured at $\VDR = -683$~mV in the middle of the Kondo valley. The fringe spacing corresponds to a cavity level spacing of $150\ \mu$eV.}\label{figS1}%}
\end{figure}

\subsection{Kondo temperature}
\begin{figure}[h]
\includegraphics[scale=1]{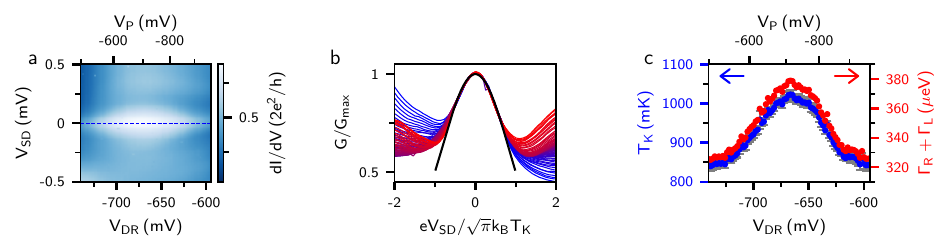}
\caption{Kondo temperature extracted from the width of the Kondo peak.
(a) Conductance measured along the blue dashed line of Fig. 1c of the main text as
a function of the bias voltage, showing the Kondo peak for the different
barrier asymmetries.
(b) Normalized conductance $G/G_{\max}$ as a function of the rescaled bias
$eV_{\rm SD}/\sqrt{\pi}k_BT_K$.
(c) Kondo temperature $T_K$ extracted from this collapse along the same line 
with the standard errors of the fit in gray
and the corresponding total tunneling rate $\Gamma$ obtained from
Eq.~(\ref{eq:TK}).}\label{figS4}%}
\end{figure}

The Kondo temperature is extracted from the bias dependence of the zero-bias anomaly as shown in Fig.~\ref{figS4}.
Panel (a) is the conductance as function of bias voltage along the blue dashed line of Fig. 1 (c) of the main text. 

Since the full width at half maximum of the Kondo peak in $dI/dV(\VSD)$ is related to $T_{\mathrm{K}}$ by $\mathrm{FWHM} \simeq 2\sqrt{\pi}k_ {\rm B}T_{\rm K}/e$ \cite{Goldhaber-Gordon_1998,Cronenwett1998,derWiel_2000,Sasaki_2000,Jespersen_2006,Kretinin}, $T_{\rm K}$ is adjusted so that the curves measured at different positions in the valley collapse onto a single universal function of $eV_{\rm SD}/\sqrt{\pi}k_{\rm B}T_{\rm K}$, as shown in panel (b). The Kondo temperature is plotted in blue in Fig. \ref{figS4} c.
The hybridization can also be estimated from $T_{\mathrm{K}}$ using the standard
relation \cite{Haldane_1978}
\begin{equation}
k_{\mathrm{B}}T_{\mathrm{K}} = \frac{\sqrt{\Gamma U}}{2}\,
\exp\!\left[\frac{\pi \ed(\ed+U)}{\Gamma U}\right],
\label{eq:TK}
\end{equation}
and is plotted in red in Fig. \ref{figS4} c.

\section{Scattering matrix of the quantum dot}
\label{sec:Smatrix}
% ======================================================================
The system is composed of a dot with an onsite energy $\epsilon_{\mathrm{d}}$ coupled to two one-dimensional leads with hopping amplitudes $V_{\mathrm{L}}$ and $V_{\mathrm{R}}$.
Evaluated at the Fermi energy, its scattering matrix reads \cite{Pustilnik, Silverstrov_2000, Pavel_2005,Brun2016}
\begin{equation}
S_{\mathrm{dot}} = \begin{pmatrix} r_{\mathrm{LL}} & t_{\mathrm{LR}} \\ t_{\mathrm{RL}} & r_{\mathrm{RR}}\end{pmatrix}
= \frac{1}{V_{\mathrm{L}}^2+V_{\mathrm{R}}^2}
\begin{pmatrix}
V_{\mathrm{L}}^2 e^{2i\delta} + V_{\mathrm{R}}^2 & V_{\mathrm{L}}V_{\mathrm{R}}\left(e^{2i\delta}-1\right)\\[2pt]
V_{\mathrm{L}}V_{\mathrm{R}}\left(e^{2i\delta}-1\right) & V_{\mathrm{L}}^2 + V_{\mathrm{R}}^2 e^{2i\delta}
\end{pmatrix},
\label{eq:S_SM}
\end{equation}
where $\delta$ is the scattering phase shift. It is related to the dot
occupancy by the Friedel sum rule, $\delta_\sigma(E_{\mathrm{F}}) = \pi\langle
n_{\mathrm{d}}\rangle_\sigma$. 

In the Kondo regime, the occupation per spin can be approximated
as~\cite{S_Gerland2000}
\begin{equation}
\langle n_{\mathrm{d}}\rangle_\sigma = \frac{1}{2\pi}
\left[\arctan\!\left(\frac{\Gamma/2}{\ed-E_{\mathrm{F}}}\right)
+\arctan\!\left(\frac{\Gamma/2}{\ed+U-E_{\mathrm{F}}}\right)\right],
\label{eq:nd_SM}
\end{equation}
where $\Gamma = \GL+\GR$ and $U$ is the charging energy. In the middle of the Kondo
valley $\langle n_{\mathrm{d}}\rangle_\uparrow = \langle n_{\mathrm{d}}\rangle_\downarrow =
1/2$ and $\delta_\sigma = \pi/2$. The transmission amplitude is
\begin{equation}
t_{\mathrm{LR}} = \frac{V_{\mathrm{L}}V_{\mathrm{R}}}{V_{\mathrm{L}}^2+V_{\mathrm{R}}^2}\,2i\sin(\delta)\,e^{i\delta},
\label{eq:t_SM}
\end{equation}
leading to the zero-temperature conductance
\begin{equation}
G = \frac{e^2}{h}\,\frac{4V_{\mathrm{L}}^2V_{\mathrm{R}}^2}{(V_{\mathrm{L}}^2+V_{\mathrm{R}}^2)^2}\sum_\sigma
\sin^2(\delta_\sigma),
\label{eq:G_SM}
\end{equation}
which is the expression used to extract the barrier asymmetry by fitting the conductance in the middle of the Kondo valley, as shown in Fig. 1f of the
main text. The reflection amplitude on the cavity side is the diagonal element
$r_{\mathrm{RR}}$, whose phase is
\begin{equation}
\delta_{\mathrm{r,RR}} = \tan^{-1}\!\left[\frac{V_{\mathrm{R}}^2\sin(2\delta)}
{V_{\mathrm{L}}^2+V_{\mathrm{R}}^2\cos(2\delta)}\right]
= \delta + \tan^{-1}\!\left[\frac{\Gamma_{\mathrm{R}}-\Gamma_{\mathrm{L}}}{\Gamma_{\mathrm{R}}+\Gamma_{\mathrm{L}}}\,\tan\delta\right],
\label{eq:deltar_SM}
\end{equation}
i.e. Eq.~(1) of the main text. Note that the reflection phase on the cavity side is noted $\delta_{\mathrm{r,dot}}$ in the main text. $\GR$ and $\GL$ are the coupling rate energies and can be expressed as 
\begin{equation}
    \Gamma_{\mathrm{L/R}}= 2 \pi \rho(E_{\rm F}) V_{\rm L/R}^2
\end{equation}
with $\rho(E_{\rm F})$ the density of states at the Fermi level.
The total reflection phase accumulated across the
valley is therefore $0$ for $\Gamma_{\mathrm{R}}<\Gamma_{\mathrm{L}}$ and $2\pi$ for
$\Gamma_{\mathrm{R}}>\Gamma_{\mathrm{L}}$, independently of $U/\Gamma$.

% ======================================================================
\section{Simulation of the Fabry--P\'erot cavity}
% ======================================================================

\begin{figure}[h]
\includegraphics[scale=1]{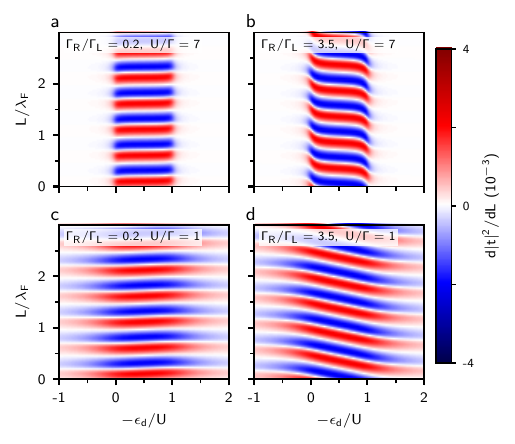}
\caption{Simulated Fabry--P\'erot interferograms of the dot--cavity system in the one-dimensional
tight-binding model: $d|t|^2/dL$ as a function of $-\ed/U$ and of the cavity length
$L/\lambda_F$, for $\GR/\GL = 0.2$ (a),(c) and $\GR/\GL = 3.5$ (b),(d).
(a),(b) Deep Kondo regime, $U/\Gamma = 7$: the fringes are unaffected for
$\GR/\GL = 0.2$, whereas for $\GR/\GL = 3.5$ they shift by $\pi$ at each of the two charge
degeneracy points, i.e.\ by $2\pi$ in total.
(c),(d) Regime of our sample, $U/\Gamma = 1$: for $\GR/\GL = 3.5$ the fringes shift
continuously across the whole valley, with the same total shift of $2\pi$.
In both regimes, the shift of the fringes follows the reflection phase
$\delta_{\rm r,dot}$ of Fig.~2(b),(d) of the main text, so that the cavity provides
a direct read-out of $\delta_{\rm r,dot}$. Parameters: $t_0/t = 0.9$, with $t_0$
the hopping parameter between sites $L$ and $L+1$.}\label{figSFP}%}
\end{figure}

Within a one-dimensional tight-binding description, the mirror at the end of the cavity is
implemented by modifying the hopping parameter between sites $L$ and $L+1$ from
$t$ to $t_0$, following the supplementary material of Refs.~\cite{Borzenet_2020, S_Fossion2025}. This yields
\begin{equation}
t_{\rm mirror}=\frac{2tt_{\rm 0}}{t^2+t^2_{\rm 0}}
\label{eq:SFP1}
\end{equation}
\begin{equation}
r_{\rm mirror}=\frac{t^2-t_{\rm 0}^2}{t^2+t^2_{\rm 0}}
\label{eq:SFP2}
\end{equation}
Using Eq.~(2) of the main text with the dot amplitudes $(t_\mathrm{LR},r_\mathrm{RR})$ given by
Eqs.~(\ref{eq:S_SM})--(\ref{eq:t_SM}), and the cavity-mirror amplitudes $(t_{\rm mirror},r_{\rm mirror})$ from Eqs.~(\ref{eq:SFP1})-(\ref{eq:SFP2}), we compute the total transmission
probability of the dot--cavity system. Four representative maps are shown in Fig.~\ref{figSFP} for $\GR/\GL = 0.2$ and $3.5$ at $U/\Gamma = 7$ and $1$.

\begin{figure}[h]
\includegraphics[scale=1]{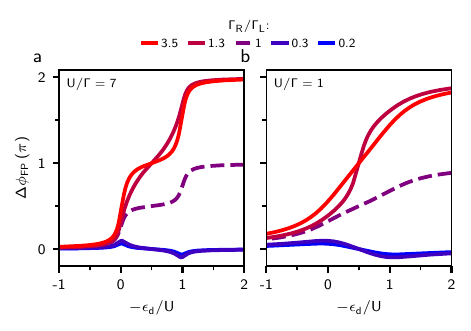}
\caption{Phase of the simulated Fabry--P\'erot fringes, extracted with the same Fourier analysis as
the measured maps of Fig.~3 of the main text: Fourier transform of $|t|^2$ along the cavity
length $L$ at each $-\ed/U$, and argument of the complex Fourier component at the dominant
Fabry--P\'erot frequency. Results for $\GR/\GL = 0.2$, $0.3$, $1$, $1.3$ and $3.5$, at
(a) $U/\Gamma = 7$ and (b) $U/\Gamma = 1$. }\label{figPhaseSFP}%}
\end{figure}

To check the code used in the analysis of the experimental data of Fig. 3, we apply the code on the simulated maps to extract the phase of the interference fringes shown in Fig. \ref{figPhaseSFP}. Comparing with Fig.~2 (b) and (d) of the main text shows that the fringe phase faithfully
reproduces the reflection phase $\delta_{r,dot}$ of the isolated dot, up to a global offset. This correspondence validates the code used in the data analysis shown in Fig. 3, where the gate voltage $V_{\rm cav}$ plays the same role as the cavity length $L/\lambda_{\rm F}$. 
\newpage 

\newpage
\section{Fourier analysis of the Fabry--P\'erot oscillations}

\begin{figure}[h]
\includegraphics[scale=0.9]{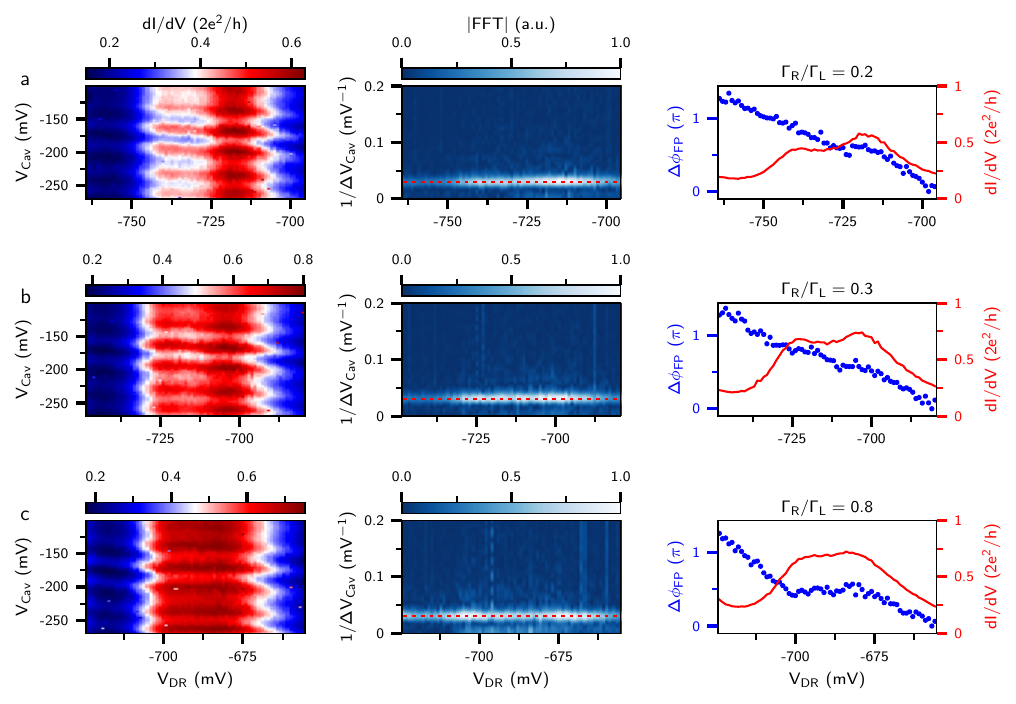}
\end{figure}

\newpage

\begin{figure}[h]
\includegraphics[scale=0.9]{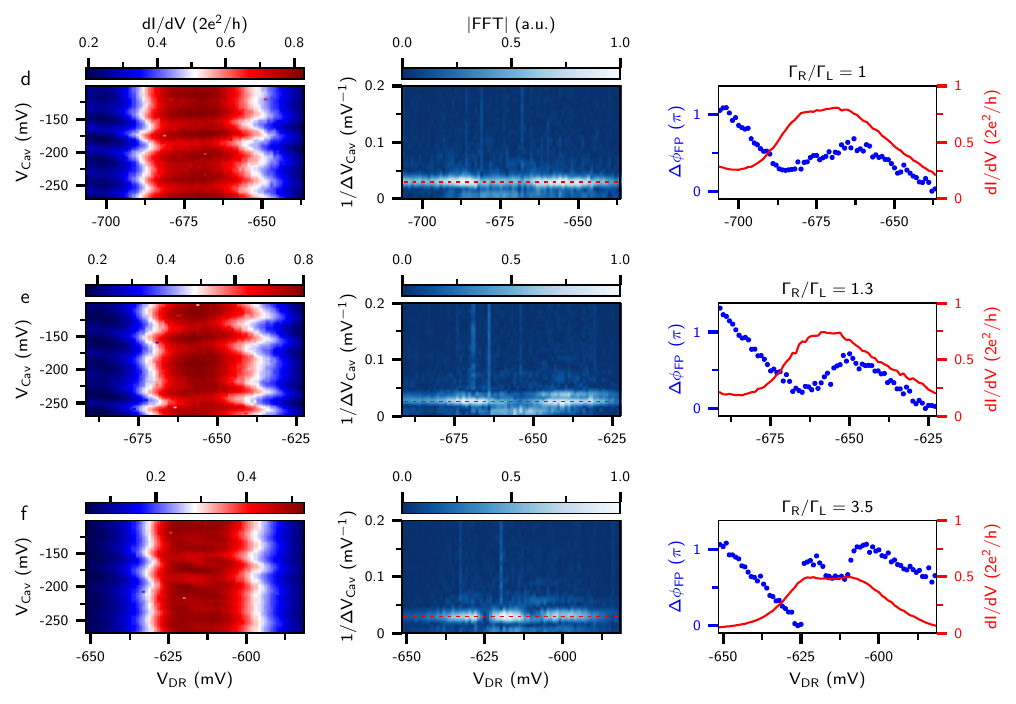}
\caption{Left: Conductance as a function of $\VDR$, which is used to sweep the dot level across the Kondo valley, and of $\Vmod$, which reveals the Fabry--Pérot oscillations. Middle: Modulus of the fast Fourier transform with respect to $\Vmod$, computed for each value of $\VDR$. The dashed line marks the dominant Fabry--Pérot frequency, at which the argument of the complex Fourier component gives the fringe phase used in the main text. Right: raw phase
$\Delta\phi_{\rm FP}$ of the fringes at this frequency (blue dots, left axis), before subtraction of
the linear drift, and conductance $dI/dV$ at $V_{\rm cav} = -131$~mV (red line, right axis).
Panels (a)–(f) correspond to panels (a)–(f) of Fig. 3 of the main text, respectively. }\label{figS5}%}
\end{figure}
\begin{figure}[h]
\includegraphics[scale=0.9]{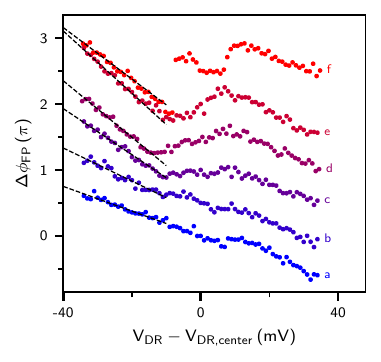}
\caption{Raw fringe phase $\Delta\phi_{\rm FP}$, in units of $\pi$, versus $\VDR - V_{\rm DR}^{\rm center}$
for the six configurations (a)--(f) of Fig.~3 of the main text, offset vertically by
$0.5\pi$ for clarity. Black dashed lines: linear drift $\phi_0(\VDR)$ fitted on the
low-$\VDR$ side of each valley, subtracted to obtain Fig.~3(g) of the main text.}
\label{figS5}%}
\end{figure}

\newpage

%======================================================================